\let\CCKernelLabel\label
\documentclass[aps,prl,twocolumn,10pt,amsmath,amssymb,superscriptaddress,nofootinbib,floatfix,nolongbibliography]{revtex4-2}
\usepackage[T1]{fontenc}
\usepackage[english]{babel}

\usepackage{array}[=2016-10-06]
\usepackage{graphicx,bm,booktabs,mathtools,microtype,amsthm,array}

\usepackage{needspace}
\usepackage{stmaryrd}
\usepackage[dvipsnames]{xcolor}
\usepackage{tikz}
\usetikzlibrary{decorations.markings}
\usepackage{listings}

\usepackage{etoolbox}
\makeatletter
\patchcmd{\@bibdataout@rev}{\eprint@enable@sw{}{,eprint="1"}}%
  {\eprint@enable@sw{,}{,eprint="1"}}{}{}
\patchcmd{\@bibdataout@aps}
  {author="08",editor="1",pages="0",title=""}
  {author="48",editor="1",pages="0",title=""}{}{}
\@ifl@t@r\fmtversion{2023-06-01}{%
  \let\label\CCKernelLabel
  \let\ltx@label\CCKernelLabel
}{}
\makeatother
\usepackage[colorlinks=true,allcolors=MidnightBlue,pdfusetitle]{hyperref}
\hypersetup{pdfauthor={Jingtao You, Linghao Song, Hong-Jian He, Xingang Chen, Yi Wang}}
\definecolor{RevisionRed}{RGB}{195,17,30}

\addto\captionsenglish{\renewcommand{\figurename}{Fig.}}
\makeatletter
\renewcommand*{\fnum@figure}{\figurename\,\thefigure}
\makeatother

\allowdisplaybreaks

\newcommand{\lsim}{{\;\raise0.3ex\hbox{$<$\kern-0.75em\raise-1.1ex\hbox{$\sim$}}\;}}
\newcommand{\gsim}{{\;\raise0.3ex\hbox{$>$\kern-0.75em\raise-1.1ex\hbox{$\sim$}}\;}}
\newcommand{\bea}{\begin{equation}}
\newcommand{\eea}{\end{equation}}
\newcommand{\beq}{\begin{equation}}
\newcommand{\eeq}{\end{equation}}
\newcommand{\ba}{\begin{array}}
\newcommand{\ea}{\end{array}}
\newcommand{\beqa}{\begin{equation}}
\newcommand{\eeqa}{\end{equation}}
\newcommand{\beqs}{\begin{subequations}}
\newcommand{\eeqs}{\end{subequations}}

\def\baa{\begin{array}}
\def\eaa{\end{array}}

\mathchardef\minus="002D
\def\nn{\nonumber}

\renewcommand{\rm}{\mathrm}
\def\leqq{\leqslant}
\def\geqq{\geqslant}
\def\({\left(}
\def\){\right)}
\def\[{\left[}
\def\]{\right]}

\def\to{\rightarrow}

\newcommand{\di}{\mathrm{d}}

\def\vs{\vspace*{1mm}}

\def\hs{\hspace*{0.3mm}}

\def\fNL{f_{\rm{NL}}}

\def\fNLCC{f_{\rm{NL}}^{\rm{CC}}}
\def\ii  {\rm{i}}

\def\tnu{\tilde{\nu}}
\def\tlambda{\tilde{\lambda}}

\newcommand{\m}{\widetilde M_R}
\newcommand{\Nt}{\widetilde N}
\newcommand{\Pz}{P_\zeta}

\newcommand{\vct}[1]{\boldsymbol{#1}}

\AddToHook{cmd/thebibliography/after}{%
  \rightskip=0pt plus 1.75em\relax
  \interlinepenalty=10000\relax
}
\allowdisplaybreaks[2]
\newcommand{\Is}{\mathcal I}
\newcommand{\ee}{\mathrm e}

\newcounter{lettersection}
\newcommand{\sect}[1]{\par\Needspace{5\baselineskip}
\stepcounter{lettersection}%
\begingroup\pdfstringdefDisableCommands{\def\\{ }\def\,{ }}%
\pdfbookmark[0]{#1}{letter.\arabic{lettersection}}\endgroup
{\raggedright\hyphenpenalty=10000\noindent\bf #1\par}\nobreak\vspace*{1.5mm}\ignorespaces}

\newcommand{\lettersubheadskip}{1.5mm}
\newcommand{\lettersubheadafterskip}{0.8mm}
\newcommand{\lettersubhead}[1]{\par\Needspace{\dimexpr4\baselineskip+\lettersubheadafterskip\relax}\vspace{\lettersubheadskip}%
\noindent{\Large$\bullet$}\,\texttt{#1:}\par\nobreak
\vspace{\lettersubheadafterskip}\nobreak\noindent\ignorespaces}

\newcommand{\cyc}{\sum_{\mathrm{cyc}}\!}
\newcommand{\bfT}{\bm t}
\newcommand{\bfP}{\vct p}
\newcommand{\bfs}{\boldsymbol{s}}

\begin{document}

\title{Analytic Full-Shape Primordial Bispectrum from Fermion Loop\texorpdfstring{\\}{ }at Finite Chemical Potential}
\author{{\sc Jingtao You}}\email{119760616yjt@sjtu.edu.cn}
\affiliation{Tsung-Dao Lee Institute $\&$ School of Physics and Astronomy, \\
Key Laboratory for Particle Astrophysics and Cosmology,\\
Shanghai Jiao Tong University, Shanghai, China}
\author{{\sc Linghao Song}}\email{lh.song@sjtu.edu.cn}
\affiliation{Tsung-Dao Lee Institute $\&$ School of Physics and Astronomy, \\
Shanghai Jiao Tong University, Shanghai, China}
\author{{\sc Hong-Jian He}}\email{hjhe@sjtu.edu.cn}
\affiliation{Tsung-Dao Lee Institute $\&$ School of Physics and Astronomy, \\
Shanghai Jiao Tong University, Shanghai, China}
\affiliation{Department of Physics, Tsinghua University, Beijing, China; \\
Center for High Energy Physics, Peking University, Beijing, China}
\author{{\sc Xingang Chen}}\email{xingang.chen@cfa.harvard.edu}
\affiliation{Institute for Theory and Computation,
Harvard-Smithsonian Center for Astrophysics,
Cambridge, MA, USA}
\author{{\sc Yi Wang}}\email{phyw@ust.hk}
\affiliation{Department of Physics and Jockey Club Institute for Advanced Study, \\
The Hong Kong University of Science and Technology, Hong Kong, China}

\begin{abstract}
Computing the full primordial bispectrum generated by fermion loops at finite
chemical potential has been a longstanding challenge.\ We derive for the first time
an analytic representation of the full bispectrum induced by Majorana or Dirac fermion triangle loops
with nonzero chemical potential, such as those generated by right-handed neutrinos.\
We obtain a compact analytic formula for the exact bispectrum whose terms can be evaluated
without numerical integration.\
This formula covers all the momentum-triangles with nonzero sides for arbitrary masses 
and chemical potentials, including the folded configuration and squeezed limit as special cases.\ 
We demonstrate analytically that the bispectrum can be substantially
enhanced at comparable momenta relative to the squeezed limit.\
We further extract the analytic background and the oscillatory Cosmological Collider (CC) signals 
for the full shape of momentum triangles in large-chemical-potential and small-mass limits.\
We identify oscillatory CC signals along three directions in the full shape function, 
which contains substantially richer information than the squeezed limit.
\end{abstract}
\maketitle
\raggedbottom


\sect{1.\,Introduction}
\vspace*{0.5mm}

Primordial non-Gaussianity can probe the particle content of the Universe during inflation\,\cite{Chen:2010xka,Wang:2013zva,Meerburg:2019qqi,Achucarro:2022qrl}.\
The Cosmological Collider (CC) program\,\cite{Chen:2009we,QSFI,Noumi:2012vr,AHM}
uses the characteristic oscillations induced by massive particles 
in primordial correlators to measure their masses and couplings\,\cite{Chen:2015lza,Baumann160703735,Xianyu220501692}.\
Of particular interest are the Standard Model fermions\,\cite{Chen:2016LoopSM,Chen:2016uwp,Chen:2016hrz,Lu:2019tjj,Hook,Hook:2019vcn}
and the right-handed neutrinos of the seesaw mechanism\,\cite{Chen,Cui:2021iie,You:2024hit,Han:2024qbw,You:2026CC}.\
Fermions couple to the inflaton in pairs and thus contribute to its bispectrum through loops.\
A derivative coupling to the rolling inflaton induces a chemical potential $\lambda$ that enhances fermion production for one helicity\,\cite{AdsheadSfakianakis,AdsheadPhen,Wang,Sou:2021juh,Deng:2026RHN}.\
This in turn amplifies the fermion-loop contributions to inflaton correlators and can make the resulting CC signals observable.\
These signals carry important information about the fermions and their interactions.

\vs

Recent analytic calculations of loop-induced CC signals have benefited from cutting rules\,\cite{Goodhew:2020hob,Melville:2021lst,Tong:2021wai,Qin:2023bjk,Qin:2023nhv,Ema},
Mellin--Barnes methods\,\cite{Sleight:2019mgd,Qin:2022fbv,Qin:2024gtr,McCune:2026vqb}
and spectral representations\,\cite{Xianyu:2022jwk,Werth:2024mjg,Liu:2026jzn}.\
Progress has also been made in evaluating fermion bubble loops\,\cite{Aoki:2026vbc,Han:2026FermionBubble} and massive scalar triangle loops\,\cite{Qin:2026yuo}.

In our earlier work\,\cite{You:2026CC}, we computed the leading nonlocal contribution from the right-handed neutrino triangle loop using the late-time approximation\,\cite{Chen}.\
Even with chemical-potential enhancement, this contribution was too small for future detections.\
In the subsequent work\,\cite{Song}, we derived the complete CC amplitude from such loops 
at leading order in the squeezed limit.\
It exceeded the nonlocal contribution by two to three orders of magnitude, a result also confirmed in Refs.\,\cite{Aoki:2026olh,McCune,Liu}.\
Yet the full squeezed amplitude $\fNLCC$ remained well below the projected sensitivity of future observations.\
This raises a big challenge and strongly motivate to search for CC signals across 
the full range of bispectrum shapes.

\vs

Recently, \cite{McCune} examined how the CC signal behaves away from the squeezed limit, 
and the authors of \cite{Liu} numerically computed the full bispectrum from  s of
a Dirac fermion triangle loop and found a large amplitude.\
However, a large bispectrum need not imply a large CC signal. 
For general configurations of the momentum triangle, it remained unclear 
how to separate the oscillations analytically from the smooth background.\
This situation has strongly motivated us to study the full shape of the primordial bispectrum 
with general configuration of the momentum triangles, 
especially those deviating from the conventional squeezed limit.

\vs

In this Letter, we derive for the first time an analytic representation of the full primordial bispectrum
generated by a Majorana or Dirac fermion triangle loop at finite chemical potential.\
For arbitrary positive masses and chemical potentials, our new method can give exact analytic results
for general configuration of momentum triangle without relying on numerical integrations.\
Under expansions of the large chemical potential and small fermion mass, we extract for the first time 
the leading analytic background and CC signals for the full shape of momentum triangles.\
We demonstrate this extraction by applying the filter directly to the full bispectrum without further approximation.\
We find that the CC signals can be much stronger and easier to observe in the oscillatory bands parallel to the folded edge than in the squeezed limit.\
This opens a new avenue for future experimental searches for CC signals.

\vspace*{3mm}
\sect{2.\,Fermion--Inflaton Interaction and Bispectrum}
\vspace*{1.5mm}

\linespread{0.95}\selectfont
\newcommand{\bispskip}{%
 \setlength{\abovedisplayskip}{4pt plus 1pt minus 1pt}%
 \setlength{\belowdisplayskip}{4pt plus 1pt minus 1pt}%
 \setlength{\belowdisplayshortskip}{4pt plus 1pt minus 1pt}}
\bispskip
For the right-handed neutrino $N$ of Majorana mass $M_R$, we consider its effective interaction with inflaton field $\phi$
through the dimension-5 interaction with shift symmetry\,\cite{You:2026CC,Song,Deng:2026RHN}:
{\small\bispskip
\begin{equation}
\mathcal L={\ii}\,\Nt^\dagger\bar\sigma^\mu\partial_\mu\Nt
\!-\!\frac{\,aM_R\,}{\,2\,}(\Nt\Nt\!+\!\mathrm{h.c.})
\!-\!\frac{\,\partial_\mu\phi\,}{\,\Lambda\,}\Nt^\dagger\bar\sigma^\mu\Nt\,,
\label{lag}
\end{equation}
}
\par\hspace*{-2.5mm}%
where $a\!=\!-(H\tau)^{-1}$ is the scale factor at conformal time $\tau\!<\!0\hs$ and with $H$ the Hubble rate,
$\Nt$ is the canonical field $\Nt\!=\!a^{\frac{3}{2}}N$,
$\bar\sigma^\mu\!=\!(1,-\vct\sigma)$ contains the three Pauli matrices $\vct\sigma\hs$, and $\Lambda$ denotes the cutoff scale.\ 
We split the inflaton as $\phi\!=\!\phi_0^{}\!+\!\delta\phi$, where $\phi_0$ is the homogeneous background and $\delta\phi$ its fluctuation.\ 
The rolling background induces a chemical potential $\lambda\!=\!\dot\phi_0/\Lambda$, where the dot denotes a derivative
with respect to the cosmic time $t\hs$.\ We define the following notations for convenience,
\begin{equation}
\m=\frac{\,M_R\,}{\,H\,}\,,\hspace*{5mm}  \tlambda=\frac{\,\lambda\,}{\,H\,}\,,\hspace*{5mm}
 \tnu=\sqrt{\m^2\!+\!\tlambda^2\,}\,.
\end{equation}
We have $\m,\tlambda\!>\!0$ and choose the Bunch-Davies vacuum $|0_{\rm{BD}}\rangle$.\ 
Let $a^{\rm{out}}_{\vct q,s}$ annihilate a fermion in a normalized late-time mode of comoving momentum 
$\vct q$ and helicity $s\!=\!\pm1$.\ The number operator
$\hat N^{\rm{out}}_{\vct q,s}\!=\!a^{{\rm{out}}\dagger}_{\vct q,s}a^{\rm{out}}_{\vct q,s}$ 
has eigenvalues 0 and 1, so its mean gives the occupation probability\,\cite{AdsheadSfakianakis}, 
{\small\bispskip
\begin{equation}
 n_s\equiv\langle 0_{\rm{BD}}|\hat N^{\rm{out}}_{\vct q,s}|0_{\rm{BD}}\rangle
 =|\beta_{q,s}|^2
 =\frac{\,\ee^{2\pi s\tlambda}\!-\!\ee^{-2\pi\tnu}\,}{\,2\sinh(2\pi\tnu)\,}\,,
 \label{occdef}
\end{equation}
}%
\par\hspace*{-2.5mm}%
where $q\!=\!|\vct q|$ and $\beta_{q,s}$ is the negative-frequency Bogoliubov coefficient.\
\nocite{Planck,SolidAngle,Singularity,HI,Babich:2004Shape,Kumar:2026dih,Creminelli}%
The last equality follows from the late-time mode expansion\,\cite{Sup}.\ Positive chemical potential favors the $s\!=\!+1$ mode with occupation $n_+$.

\vs  

The primordial curvature perturbation is related to the inflaton fluctuation
by $\zeta\!=\!-H\delta\phi/\dot\phi_0$.\ We normalize the dimensionless curvature power spectrum
$\Pz\!=\!H^4/(4\pi^2\dot\phi_0^2)$ to its observed value of
$2.1\!\times\!10^{-9}$\,\cite{Planck}.\
For $k_i\!=\!|\vct k_i|$, we use the bispectrum shape function $S$\,\cite{Chen,You:2026CC,Song} or the normalized template $\mathcal C$ with non-Gaussian amplitude $\fNL$\,\cite{Liu},
{\small\bispskip
\begin{equation}
 \begin{aligned}
 \langle\zeta_{\vct k_1}\zeta_{\vct k_2}\zeta_{\vct k_3}\rangle'
 &=\frac{\,(2\pi)^4\Pz^2\,}{\,(k_1k_2k_3)^2\,}\,S(k_1,k_2,k_3)\\
 &=\frac{\,18(2\pi^2\Pz)^2\,}{\,5(k_1k_2k_3)^2\,}\,\fNL\,\mathcal C(k_1,k_2,k_3)\,.
 \end{aligned}
 \label{amp}
\end{equation}
}%
\par\hspace*{-2.5mm}%
The prime indicates that we omit the momentum-conserving factor $(2\pi)^3\delta^{(3)}(\sum_i\!\vct k_i)$.\
Thus, we have the relation $\fNL\mathcal C\!=\!\frac{\,10\,}{\,9\,}S\hs$
and the shape function $S$ follows from the three-point inflaton correlator,
%
{\small\bispskip
\begin{equation}
S(k_1,k_2,k_3)=-\frac{\,(k_1k_2k_3)^2\,}{\,2\pi H^3\!\sqrt{\Pz\,}\,}\,\langle\delta\phi_{\vct k_1}\delta\phi_{\vct k_2}\delta\phi_{\vct k_3}\rangle'\,.
 \label{norm}
\end{equation}
}%
\par\hspace*{-2.5mm}%
For the right-handed Majorana neutrino, the triangle fermion loop gives\,\cite{Song}:
{\small\bispskip
\begin{align}
\label{eq:parent}
\hspace*{-3mm}
\langle\delta\phi_{\vct k_1}\delta\phi_{\vct k_2}\delta\phi_{\vct k_3}\rangle'
= &\frac{\,(-\ii)^3\,}{\,\Lambda^3\,}
\!\!\sum_{a,b,c=\pm1}\!\!a\hs b\hs c\!\int_{-\infty}^{0}\!\!\!\di\tau_1\,\di\tau_2\,\di\tau_3
\\[-1mm]
& 
\times\!\prod_{i=1}^{3}\!\mathcal F_{\mu_i a_i}(\vct k_i,\tau_i)
\!\!\int\!\!\!\frac{\,\di^3q\,}{\,(2\pi)^3\,}\!\!
\sum_{j=1}^{8}\!\mathcal Y_{abc}^{\mu_1\mu_2\mu_3}(j)\,,
\nn
\end{align}
}%
\par\hspace*{-2.5mm}%
where $(a_1,a_2,a_3)\!=\!(a,b,c)$ denote the forward $(+1)$ and backward $(-1)$ Schwinger--Keldysh branches.\
The differentiated external inflaton propagator is given by 
{\small\bispskip
\begin{equation}
\mathcal F_{\mu a}(\vct k,\tau)=(\partial_\tau,-{\ii}\,\vct k)_\mu
\frac{\,H^2(1\!-\!{\ii}\,ak\tau)\hs\ee^{{\ii}\,ak\tau}\,}{\,2\hs k^3\,}\,.
\label{eq:externalSource}
\end{equation}
}%
\par
\begin{figure}[t]
\centering
\includegraphics[width=.615\columnwidth,trim=15bp 11bp 15bp 11bp]{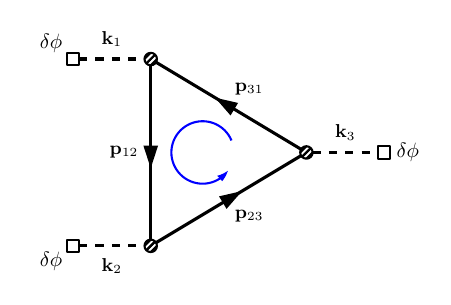}
\vspace*{-3mm}
\caption{Illustrative Feynman diagram with Wick contraction ($j\!=\!1$) in Eq.\eqref{eq:parent}.\ 
The solid and dashed lines denote Majorana and inflaton propagators respectively.\ 
The other seven diagrams are shown in Fig.\,2 of Ref.\,\cite{You:2026CC}.}
\label{fig:triangle}
\end{figure}

\hspace*{-2.5mm}%
The three fermion lines in $\mathcal Y_{abc}^{\mu_1\mu_2\mu_3}(j)$ carry momenta
$(\vct p_{12},\vct p_{23},\vct p_{31})\!=\!(\vct q\!+\!\vct k_1,\vct q\!-\!\vct k_3,\vct q)$.\
The eight Wick contractions ($j\!=\!1,\ldots,8$) in Eq.\eqref{eq:parent} combine into a single Nambu trace.\ Fig.\,\ref{fig:triangle} illustrates the $j\!=\!1$ contraction.
In this analysis, we set $k_1\!\geqslant\!k_2\!\geqslant\!k_3\!>\!0$ 
and measure momenta in unit of $k_1$.\ Thus, defining  
$(x,y)\!=\!(k_2/k_1,k_3/k_1)$ we describe the triangle's three sides by $(1,x,y)$.\  
The isosceles edge $x\!=\!1$ and the folded edge  $x\!+\!y\!=\!1$ 
meet in the squeezed limit $y\!\to\!0\hs$.\ 
The third edge is $x\!=\!y\hs$.

\vspace*{3mm}
\sect{3.\,Analytic Formulas for the Full Bispectrum}
\vspace*{0.5mm}

In this section, we present an exact analytic representation of the
full bispectrum induced by the fermion triangle loop for arbitrary
positive fermion mass and chemical potential.\
We will provide an explicit prescription for evaluating the bispectrum
without numerical integration while retaining all Schwinger-Keldysh
time orderings, which differs from a pure numerical analysis in the literature\,\cite{Liu}.\  

We note that in the squeezed limit the leading oscillation factorizes into hard and soft parts\,\cite{Song}, 
but this scale separation gets lost at comparable momenta.\ 
We perform a proper transformation of loop variables 
that allows us to smoothly expand integral about the folded configuration and integrate them term by term.
For this, we define $\alpha\!=\!x/(x\!+\!y)$ and $\beta\!=\!1\!-\!\alpha\hs$,
and parametrize the opening angle $\vartheta$ between $\vct k_2$ and $\vct k_3$ by
{\small
\begin{equation}
\label{sec3:angle}
\hspace*{-9mm}
\chi=\tan^2\!\frac{\,\vartheta\,}{\,4\,}=\frac{\,1\!-\!c_*^{}\,}{\,1\!+\!c_*^{}\,}\,,
\hspace*{4mm}
c_*^{}=\cos\!\frac{\,\vartheta\,}{\,2\,}
=\sqrt{\!\frac{\,1\!-\!(x\!-\!y)^2\,}{\,4\hs x\hs y\,}\,}\,.
\end{equation}
}%
\par\hspace*{-2.5mm}%
Thus, all physical triangles lie between the folded edge ($\chi\!=\!0$)
and the equilateral point ($\chi\!=\!\frac{\,1\,}{\,3\,}\hs$).\
For the Majorana fermion loop, we derive the bispectrum shape function as follows:
\begin{equation}
 \boxed{\displaystyle \fNL\hs\mathcal C=\frac{\,10\,}{\,9\,}S(1,x,y)
 =\sum_{n=0}^{\infty}\!C_n\chi^n\,,}
 \label{foldseries}
\end{equation}
where $C_0\!=\!\frac{\,10\,}{\,9\,}S(1,\alpha,\beta)$ is the bispectrum on the folded edge,
and $C_1$ gives its first derivative with respect to $\chi$ at $\chi\!=\!0$ for fixed $\alpha\hs$.\ 
For $\frac{\,1\,}{\,2\,}\!\leqq\!\alpha\!<\!1$ and $\m,\tlambda\!>\!0\hs$,
the series is analytic for $|\chi|\!<\!1$ and converges absolutely and uniformly 
for $|\chi|\!\leqq\!\frac{\,1\,}{\,3\,}\hs$.\  

\lettersubhead{Expansion Coefficients ${C}_n$}
We use $w$ in place of $\chi$ for coefficient extraction
and retain terms of total degree $n\!+\!|\bm a|\leqslant N$.\
At angular order $n$, the coefficient $C_n$ is expressed as
$C_n\!=\!\lim_{N\to\infty}^{}U_{N,n}^{}\hs$, 
with $U_{N,n}^{}$ given by
\begin{equation}
\label{sec3:angular}
\hspace*{-2mm}
 U_{N,n}=-\frac{\,160\,}{\,9\,}\Pz\tlambda^6[w^n]\!\!
 \left[
 \sum_{|\bm a|\leqslant N-n}\!
 G_{\bm a}(w)H_{\bm a,N}(w)
 \right]\,.
\end{equation}
Throughout this paper, $[w^n]f(w)$ denotes the coefficient
of $w^n$ in the Taylor expansion of $f(w)$ about $w\!=\!0\hs$,
with analogous notation for multivariate expansions.\
For $N\!\geqq\! n\hs$, the sum runs over exactly
$\binom{N\!-\!n\!+\!3}{3}$ triples $\bm a\!\in\!\mathbb Z_{\geqslant0}^3$
with $|\bm a|\!=\!\sum_i\!a_i^{}$ and requires no numerical integration.

\lettersubhead{Generating Functions for $G_{\bm a}$ and $H_{\bm a,N}$}
The spatial moments $G_{\bm a}$ depend only on the triangle.\
The coefficients $H_{\bm a,N}$ encode the fermion dynamics and all
Schwinger--Keldysh (SK) orderings.\
With auxiliary variables $\bfT\!=\!(t_i)$,
we use the following rescaled momenta 
$\bm\kappa$ and $\bfP\!=\!(p_i)\hs$, 
{\small
\begin{subequations}
\label{sec3:geometry}
\begin{align}
 \bm\kappa &=\sqrt{\frac{\,1\!+\!w\,}{\,1\!-\!w\,}\,}
 \left(\!\sqrt{1\!-\!\frac{\,16\alpha\beta w\,}{\,(1\!+\!w)^2\,}\,},\,\alpha,\,\beta\!\right)\,,
 \label{sec3:kappa}
 \\[1mm]
 p_i^{} &= \tfrac{\,1\,}{\,2\,}\sqrt{\frac{\,1\!+\!t_i\,}{\,1\!-\!t_i\,}\,}\,,\;
 K_{ii}=p_i^2\,,\; K_{j\ell}=
 \tfrac{\,1\,}{\,2\,}(p_j^2\!+\!p_\ell^2\!+\!\kappa_i^2)\,,
 \label{sec3:gram}
\end{align}
\end{subequations}
}%
\par\hspace*{-2.5mm}%
where $K$ is symmetric and $(i,j,\ell)$ cyclic.\
With $\Delta\!=\!\sqrt{\det K\,}$, $U_\triangle\!=\!p_1p_2p_3\!+\!\cyc p_i K_{j\ell}\hs$,
and $\bfT^{\bm a}\!=\!\prod_i t_i^{a_i}$, we thus have
{\small
\predisplaypenalty=0
\begin{equation}\label{sec3:moments}
 \begin{pmatrix}G_{\bm a}\\[1.5mm] 
 H_{\bm a,N}\end{pmatrix}
 =[\bfT^{\bm a}]\!\left[
 \frac{\,1\,}{\,\prod_i(1\!-\!t_i)\,}\!\!
 \begin{pmatrix}
 \dfrac{\,\pi\,}{\,4\Delta\,}\arctan\dfrac{\,\Delta\,}{\,U_\triangle\,}
 \\[3mm]
 \frac{\,1\,}{\,8\,}T^{[N]}(\bfP;\bm\kappa)
 \end{pmatrix}\right]\,.
\end{equation}}

\lettersubhead{Time-Integrated Loop Kernel $T^{[N]}$}
At fixed loop momentum, $T^{[N]}$ approximates the kernel
obtained by integrating over the three vertex times and summing
over fermion helicities and SK orderings.
{\small
\begin{equation}\label{sec3:density}
 T^{[N]}=\frac{\,\sum_{\bfs}\!w_{\bfs}
 {[u_1u_2u_3]\bigl[\mathcal Z_{\bfs}(\bm u)\bigr]}
 {\mathcal Z_{\bfs}^{-1}(\bm0)}\,}
 {\,128\tlambda^3\kappa_1\kappa_2\kappa_3\exp_{N_t}(L\sum_i\!\kappa_i)\,}\,.
\end{equation}
}%
\par\hspace*{-2.5mm}%
For each helicity configuration $\bfs\in\{\pm1\}^3$,
the spin weight $w_{\bfs}$ arises from the trace of the
helicity projectors, while the generating function
$\mathcal Z_{\bfs}$ encodes the time evolution and all
SK orderings.\
We introduce three commuting auxiliary variables
$\bm u\!=\!(u_i)$ with $u_i^2\!=\!0$, each labeling one
interaction vertex.\
With $d_i\!=\!s_ip_i$, we have
\begin{subequations}
\label{sec3:spin}
{\small
\begin{align}
 w_{\bfs} &=\frac{\,1\,}{\,4\,}\left(1\!+\!\cyc\frac{\,K_{j\ell}\!-\!\kappa_i^2\,}{\,d_jd_\ell\,}
 \right)\,,
 \label{sec3:weight}
\\
\mathcal Z_{\bfs} (\bm u)&=\det(RH_{\rm{in}}R^\dagger)\,.
\label{sec3:det}
\end{align}
}%
Here $H_{\rm{in}}$ encodes the initial fermion state,
and $R$ is the projected transfer matrix.\
The Hermitian conjugation in $R^\dagger$ acts only on
the expansion coefficients, leaving the auxiliary
variables $\bfT,w,\bm u$ unchanged.
Let $I_j$ denote the $j\times j$ identity matrix and $\sigma_i$ the
Pauli matrices.\  Setting
$F\!=\!\tlambda\sigma_3\!+\!\m\sigma_1$, we have
\begin{equation}\label{sec3:initial}
 H_{\rm{in}}=I_3\otimes
 \left(\!I_2\!+\!\frac{\,\tanh(\pi\tnu)\,}{\,\tnu\,}F\!\right)\,.
\end{equation}
\end{subequations}
\par\hspace*{-2.5mm}%
To construct $R$, we use two $6\times6$ vertex
matrices $V_0$ and $V_1$ with zero diagonal blocks.\
For any permutation $(i,j,\ell)$ of $(1,2,3)$, we set
\begin{subequations}\label{sec3:vertices}
\begin{align}
(V_0)_{j\ell}&=u_i(d_\ell\!-\!d_j)I_2\,,
\label{sec3:vzero}
\\[1mm]
(V_1)_{j\ell}&=\kappa_i[(V_0)_{j\ell}\!+\!u_i\kappa_i\sigma_3]\,.
 \label{sec3:vone}
\end{align}
\end{subequations}
Define $\mathcal E\!=\!\sum_i\!\kappa_i u_i\partial_{u_i}$ and
$Q\!=\!\operatorname{diag}(d_i)\otimes\sigma_3\hs$.\ 
Set the Euclidean time cutoff $L\!=\!10(N\!+\!1)/\beta$ and
the Taylor order $N_t\!=\!\lceil 36L \rceil$.\ 
Starting from $X_{-1}\!=\!0$ and $X_0\!=\!I_6^{}\hs$, we iterate
the recurrence for $r\!=\!1,\ldots,N_t$,
{\small 
\begin{equation}
\label{sec3:recurrence}
\hspace*{-2mm}
rX_{r}\!-\!{\ii}\,[I_3\otimes F,X_{r}]
 =L(\mathcal E\!-\!Q\!+\!{\ii}\,V_0)X_{r-1}
 \!+\!{\ii}\,L^2 V_1X_{r-2}\,,
\end{equation}
}%
\par\hspace*{-2.5mm}%
where $[A,B]\!=\!AB\!-\!BA\hs$.\
The projection and truncated exponential are given by the following:
\begin{equation}
\label{sec3:projection}
R=[I_3\!\otimes\!(1,1)]\!\sum_{r=0}^{N_t}\!X_{r}\,, \hspace*{5mm}
\exp_{N_t}^{}(z)=\sum_{r=0}^{N_t}\!\frac{\,z^{r}\,}{\,r!\,}\,.
\end{equation}

\vspace*{2mm}
\lettersubhead{Convergence of Function $U_N(\chi)$}
Set $U_N(\chi)\!=\!\sum_{n=0}^N\!U_{N,n}\chi^n$ and $U_{-1}\!=\!0\hs$.\
Pairing adjacent orders, we obtain the following absolutely convergent series:
\begin{equation}\label{sec3:paired}
\fNL\hs\mathcal C=\sum_{m=0}^\infty\!
\Big[U_{2m+1}^{}(\chi) \!-\! U_{2m-1}^{}(\chi)\Big]\,.
\end{equation}
Each difference $U_{2m+1}(\chi)\!-\!U_{2m-1}(\chi)$ requires
only finite sums, elementary functions and finite matrix
recurrences.\ 
Correcting the last two spatial degrees before a five-term average,
we bound the absolute tail by $O((1\!+\!\log\!N)N^{-\frac{3}{2}})$\,\cite{Sup}.

\vspace*{4mm}
\sect{4.\,Analytic Background and CC Oscillations}
\vspace*{0.5mm}

\begin{figure*}[t]
\centering
\includegraphics[width=.90\textwidth]{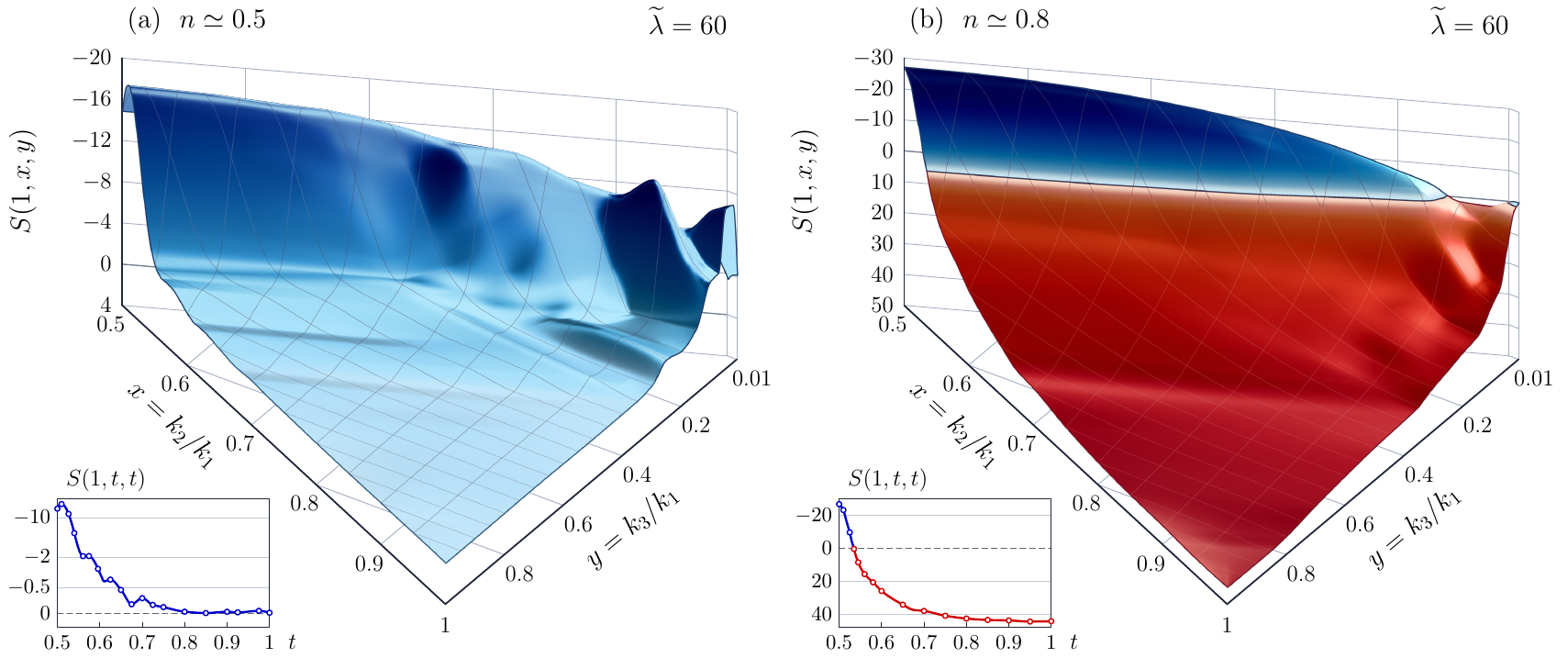}
\vspace*{-3mm}
\caption{Majorana shape $S(1,x,y)$ at $\tlambda\!=\!60$.\ We set $n\simeq\ee^{-\pi\m^2/\tlambda}$.\ Both surfaces have linear vertical scales increasing downward.\ Blue denotes negative $S$ and red colors denote positive $S$.\ The insets trace $S(1,t,t)$ from symmetric folding to the equilateral point.\ Inset (a) uses a nonlinear vertical scale and (b) is linear.\
Open circles denote direct numerical evaluations.\ }
\label{surfaces}
\end{figure*}

In this section, in order to extract the non-Gaussianity and physical information, we decompose the complete correlator into a background part $\mathcal B(1,x,y)$  and an oscillatory signal part $\mathcal O(1,x,y)$.

To understand the analytic structure of the background and CC signal,
we consider expansions of the small mass $\m$ and of the large chemical potential
$\tlambda\hs$.\ At the leading order of the $\m$ and $\tlambda$ expansions, 
both of these two parts could be explicitly extracted  
with a clear physical picture. 

\vspace*{2mm}
\lettersubhead{Structure of the Analytic Background}
At large chemical potential and fixed $\m^2/\tlambda$, the occupation probability of a positive-helicity fermion mode in Eq.\eqref{occdef} approaches
\begin{equation}
 n=\frac{\,\ee^{2\pi\tlambda}\!-\!\ee^{-2\pi\tnu}\,}{\,2\sinh(2\pi\tnu)\,}\longrightarrow\!\ee^{-\pi\m^2/\tlambda}\,.
 \label{occupation}
\end{equation}

Away from the folded limit, the leading contribution at large chemical potential comes from loop momenta much larger than the external momenta, so the three internal fermion lines in Fig.\,\ref{fig:triangle} carry nearly equal momenta.\
Each positive-helicity fermion mode undergoes nonadiabatic particle production when its physical momentum redshifts to the chemical potential, $q/a\!\simeq\!\lambda$, or equivalently $|q\tau|\!\simeq\!\tlambda$.\
The time separation between the production events of the three modes is $\Delta t_{\rm{sep}}\!\sim\!1/(H\tlambda)$, whereas particle production for each mode lasts for $\Delta t_{\rm{prod}}\!\sim\!1/(H\sqrt{\tlambda\,})$.\
Since $\Delta t_{\rm{sep}}\!\ll\!\Delta t_{\rm{prod}}$, the three production intervals overlap.\
Consequently, all three external inflaton modes respond to the same fluctuation in fermion occupation at leading order, each through its own response function.\
By the Pauli exclusion principle, a fermion mode is either occupied ($N\!=\!1$) or empty ($N\!=\!0$), with probabilities $n$ and $1\!-\!n$, respectively.\
The occupation number thus follows a Bernoulli distribution.\ Therefore, the connected three-point function is proportional to the third cumulant of the occupation fluctuations,
$\langle(N\!-\!n)^3\rangle_c\!=\!n(1\!-\!n)(1\!-\!2n)$,
while the overlap of the three inflaton response functions determines the momentum dependence.\
The conversion from $\delta\phi$ to $\zeta$ in Eq.\eqref{norm} reverses the sign, giving the leading background
as follows:
\begin{equation}
\boxed{\mathcal B(1,x,y)\!\simeq\!8\Pz\tlambda^6\,n(1\!-\!n)(2n\!-\!1)\,\Is(1,x,y)\,,} \label{bulkbackground}    
\end{equation}
where $\Is(1,x,y)$ is the function of the three momenta $k_i\hs$,
\begin{equation}
\Is=\frac{\,1\,}{\,3\,}\!-\!\sum_i\!\frac{\,d\!-\!2(k_i/k_t)^3\,}{\,12p\,}\ln(1\!-\!v_i)\,, \label{bulkshape}
\end{equation}
\noindent
where the quantities $k_t\!=\!\sum_i\!k_i$, $v_i\!=\!2k_i/k_t\!<\!1$, $p\!=\!k_1k_2k_3/k_t^3$, and $d\!=\!\sum_i\!(k_i/k_t)^3$.\

\vs 

The three zeros of the occupation factor have two distinct origins.\ An empty or fully occupied mode cannot fluctuate.\ At half filling, the fluctuations $\pm 1/2$ are equally likely and their contributions cancel.\ Exchanging particles and holes sends $n$ to $1\!-\!n$ and reverses the sign of the leading background\,\cite{Liu}.

\begingroup
\newcommand{\splitspacing}{%
 \setlength{\abovedisplayskip}{4pt plus 1pt minus 1pt}%
 \setlength{\belowdisplayskip}{4pt plus 1pt minus 1pt}%
 \setlength{\belowdisplayshortskip}{4pt plus 1pt minus 1pt}}
\splitspacing
\lettersubhead{Structure of the Oscillatory Signal}
In order to extract a clear expression of the oscillatory signal, we work on a small mass expansion.

\vs 

Taking the leading order of the small mass expansion, we could make a rotation $\Nt\!=\!\ee^{-{\ii}\,\phi/\Lambda}\chi$ to remove the derivative coupling in Eq.\eqref{lag}.\ The inflaton field enters through the mass term $-\tfrac{\,1\,}{\,2\,}aM_R\,\ee^{-{\ii}\,2\phi/\Lambda}\chi\chi\!+\!\mathrm{h.c.}$\ Expanding the phase in $\delta\phi$ gives two ways to produce the same fermion pair in Fig.\,\ref{paircut}.\ A single mode $i$ couples to the pair on the right, whereas
the modes $(j,\ell)$ couple to it together on the left.\ Each amplitude is linear in $M_R$, so the interference starts at order $\m^2\hs$.\ We then take the large-chemical-potential limit ($\tlambda\!\gg\!1$) at this order\,\cite{Sup}.

\vs 

The two internal propagators carries momentum of magnitude $k_i$ and conformal energy 
$E\!\geqslant\!k_i$.\ The mass phase oscillates at $2\dot\phi_0/\Lambda\!=\!2\lambda$.\ 
Each time integral is dominated by the instant when the total physical energy at that vertex redshifts to 
$2\lambda\hs$.

\par\smallskip
\noindent
\begin{minipage}{\columnwidth}
\vspace{3mm}
\centering
\includegraphics[trim=1bp 1bp 1bp 1bp]{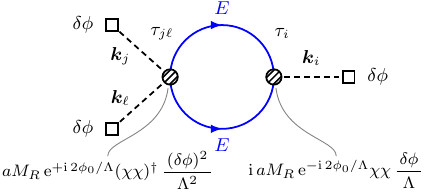}
\makeatletter\def\@captype{figure}
\makeatother
\vspace*{-2mm}
\caption{Effective fermion bubble diagram for the CC signal at order $\m^2$.\ An on-shell fermion pair of total conformal energy $E$ couples to modes 
$(j,\ell)$ on one SK branch and to mode $i$ on the other.\ 
The rotated couplings are shown below the corresponding vertices.}
\label{paircut}
\vspace{2.5mm}
\end{minipage}
\par\smallskip

Stationary phase gives the resonance times as $|\tau_i|\!\simeq\!\frac{\,2\tlambda\,}{\,E\!+\!k_i\,}\,,$ and $
 |\tau_{j\ell}|\!\simeq\!\frac{\,2\tlambda\,}{\,E\!+\!k_j\!+\!k_\ell\,}$.
At threshold $E\!=\!k_i$, the two times reduce to $|\tau_i|\!\simeq\!\tlambda/k_i$ and $|\tau_{j\ell}|\!\simeq\!2\tlambda/k_t$.\ The number of e-folds between the two interactions is given  by
{\small\splitspacing
\begin{equation}
 \Delta N = \ln\frac{\,|\tau_i|\,}{\,|\tau_{j\ell}|\,} = \ln\frac{\,k_t\,}{\,2k_i\,}\,.
 \label{pairefolds}
\end{equation}
}%
\par\hspace*{-2.5mm}%
The pair acts as a clock, accumulating a phase $2\tlambda\Delta N$.\ Interference then produces 
the following oscillation behavior:
{\small\splitspacing
\begin{equation}
\cos(2\tlambda\Delta N)
 =\cos\!\left(\frac{\,2\lambda\,}{\,H\,}\ln\frac{\,2k_i\,}{\,k_t\,}\right)\,.
 \label{pairclock}
\end{equation}
}%
\par\hspace*{-2.5mm}%
After integration over $E$, the oscillation in Eq.\eqref{pairclock} carries a relative weight of $v_i^2/(1\!-\!v_i)^2$.\ Summing over the three choices for the right-hand leg $i$ in Fig.\,\ref{paircut}, we derive the following:
{\small\splitspacing
\begin{equation}
 \boxed{\displaystyle
 \mathcal{O}(1,x,y)\!\simeq\!\frac{\,\pi\,}{\,2\,}\Pz\m^2\tlambda^3\!
 \sum_{i=1}^3\!\frac{\,v_i^2\,}{\,(1\!-\!v_i)^2\,}\cos(2\tlambda\ln v_i)\,.}
 \label{interiorclock}
\end{equation}
}

\vs 

\par\hspace*{-2.5mm}%
Eq.\eqref{interiorclock} is general for the full shape and covers the squeezed limit.\
The squeezed limit selects the soft channel with momentum $k_3^{}$ ($i\!=\!3$) in Fig.\,\ref{paircut}.\ 
In the collinear configuration of Ref.\,\cite{Song}, our ordering gives $x\!+\!y\!=\!1$ and $\rho\!=\!k_3/k_2\!=\!y/x\!\to\!0$.\ 
Since $v_1\!=\!1$ and $v_2\!\to\!1$, we apply Eq.\eqref{interiorclock} only to the soft leg.\ 
For this leg, we have $v_3\!=\!\rho/(1\!+\!\rho)$, so $v_3/(1\!-\!v_3)\!=\!\rho$ holds exactly.\ 
The phase correction $2\tlambda\ln(1\!+\!\rho)$ vanishes as $\rho\!\to\!0$ 
for fixed large $\tlambda\hs$, and thus Eq.\eqref{interiorclock} becomes: 
{\small\splitspacing
\begin{equation}
 \mathcal{O}_3\simeq\frac{\,\pi\,}{\,2\,}\Pz\m^2\tlambda^3\rho^2
 \cos\!\left(2\tlambda\ln\frac{\,1\,}{\,\rho\,}\right)\,,
 \label{softchannel}
\end{equation}
}%
\par\hspace*{-2.5mm}%
which gives the result of squeezed limit in Ref.\,\cite{Song}.\ At finite mass, it's natural to retain the frequency to $2\tnu$.

\vspace*{3mm}
\lettersubhead{Full Bispectrum for a General Triangle}
Adding all three channels to the analytic background gives the full shape for a general triangle,
\begin{equation}
 \boxed{S(1,x,y) = \mathcal{B}(1,x,y)\!+\!\mathcal{O}(1,x,y)\,.}
 \label{fulltriangle}
\end{equation}
\endgroup
\noindent
In the small-mass and large chemical-potential limit, the analytic background $\mathcal{B}$ is of order 
$\tlambda^5$, whereas the oscillatory signal $\mathcal{O}$ is of order $\tlambda^3$.\ 
This implies that the background dominates the full correlator and that the amplitude of the CC signal is suppressed by a factor $\tlambda^{-2}$ relative to the full correlator.

\vspace*{3.5mm}
\sect{5.\,Featuring the CC Signal Beyond Limits}
\vspace*{0.5mm}

\begin{figure*}[!t]
\centering
\begin{tikzpicture}[inner sep=0pt,outer sep=0pt]
  \node[anchor=south west] (maps) at (0,0)
    {\includegraphics[trim=22bp 7bp 24bp 5bp,clip,width=0.55\textwidth]{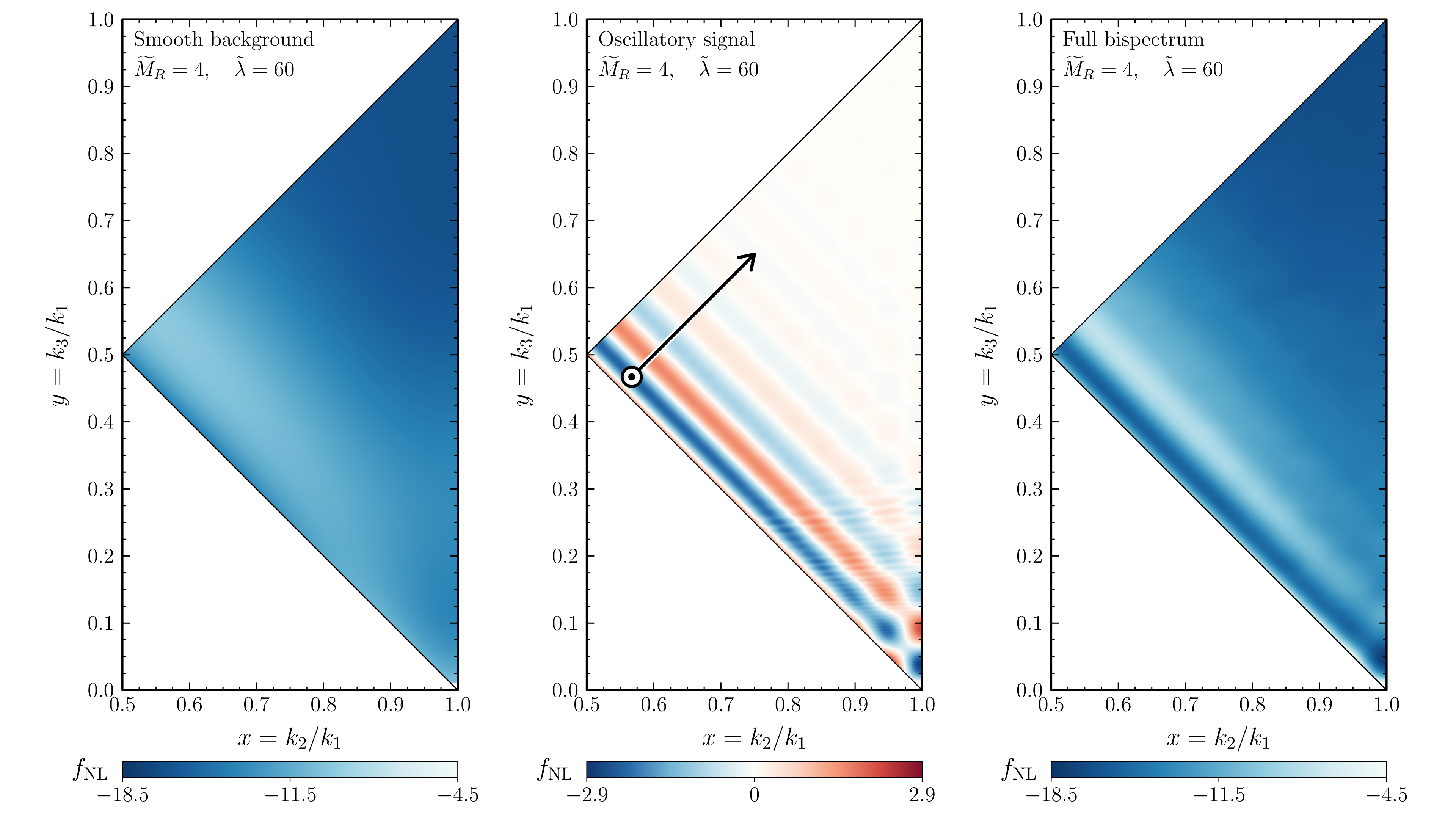}};
  \path[overlay,every node/.style={anchor=north,font=\small,yshift=-3pt}]
    (maps.south west) -- (maps.south east)
    node[pos=.1827] {(a)}
    node[pos=.5205] {(b)}
    node[pos=.8582] {(c)};
\end{tikzpicture}\hfill
\includegraphics[trim=66bp 2bp 60bp 2bp,clip,width=0.43\textwidth]{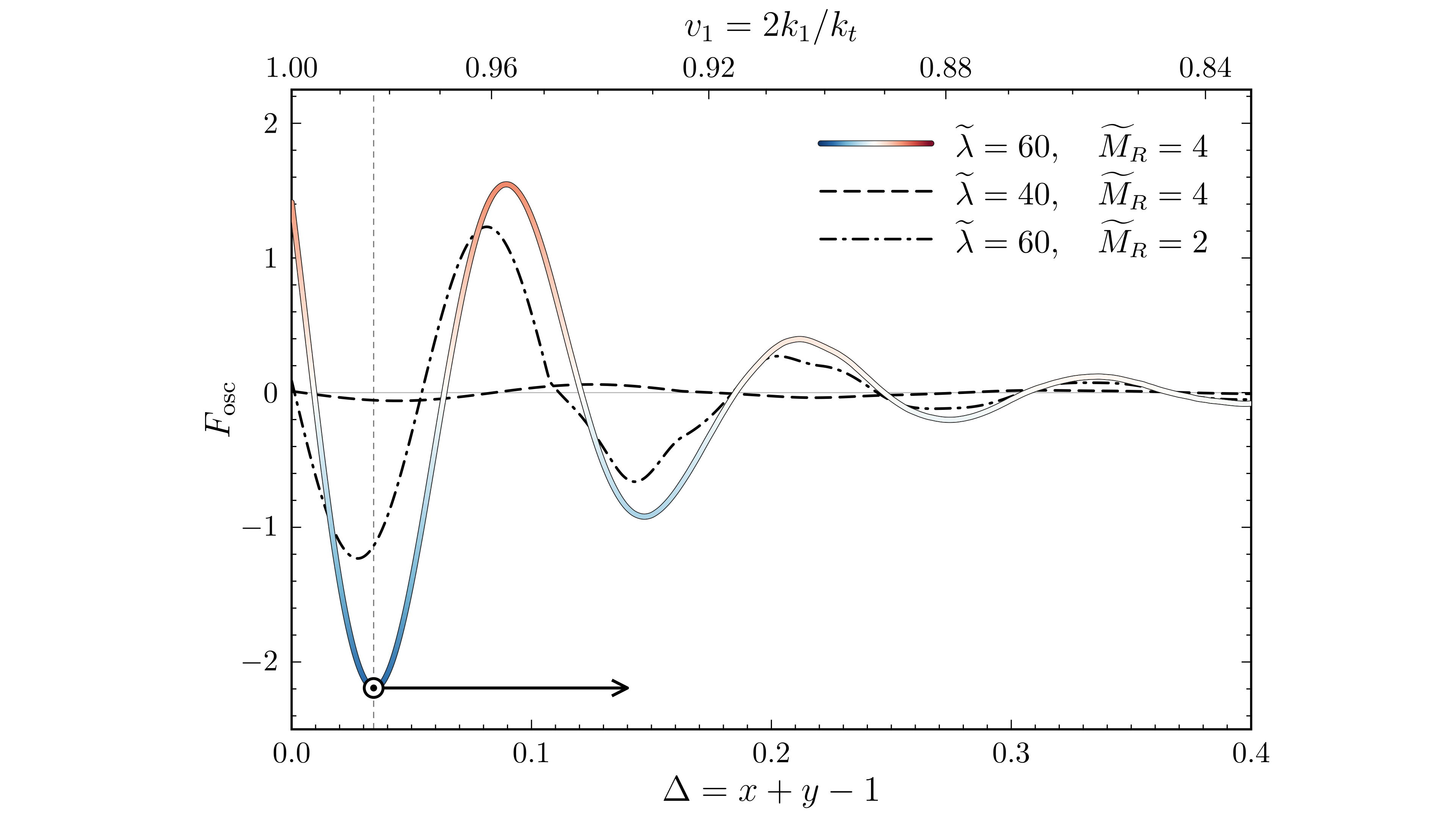}\par\vspace*{1mm}
\begin{minipage}[t]{0.485\textwidth}
\caption{One Majorana fermion at $\m\!=\!4$ and $\tlambda\!=\!60$.\ The panels show, from left to right, the smooth background, the filtered oscillation and the full bispectrum $\fNL\mathcal{C}(1,x,y)$.\ The outer panels share a scale, while the middle panel uses a separate scale centered on zero.}
\label{filteredmaps}
\end{minipage}\hfill
\begin{minipage}[t]{0.485\textwidth}
\caption{\vphantom{$\m$}Oscillatory component of the Majorana fermion bispectrum
along the cut $x\!-\!y\!=\!0.10\hs$, perpendicular to the folded edge.\
The colored solid curve corresponds to the middle panel of
Figure\,\ref{filteredmaps}, with the same color scale.\
The circled point and the arrow mark the same momentum configuration
and direction as in that panel.\
The arrow points away from the folded edge toward increasing
$\Delta\!=\!x\!+\!y\!-\!1$, or, equivalently decreasing $v_1\!=\!2k_1/k_t$.}
\label{fig:osc-comp}
\end{minipage}\par\vspace*{-3mm}
\end{figure*}

In this section, we analyze the bispectrum full shape and present sample plots to demonstrate the physical picture.\ 
We discuss the key features that are essential for comparing with the observations.

\vs 

In Figure\,\ref{filteredmaps}, we plot the shape of the bispectrum for benchmarks 
$\m\!=\!4$ and $\tlambda\!=\!60\hs$.\  
For the average occupation number $n\!<\!1/2$, we see that the signal shows up as oscillations 
around a negative background, where the negative sign can be estimated by Eq.\eqref{bulkbackground}.\ 

\vs 

In this figure, the CC signal is most viable in the middle panel, 
where the smooth background (left panel) is subtracted by applying a filter that retains oscillations in each $\ln v_i$ at frequency $2\tnu$.\ 
The smoothness of the remaining background indicates the effectiveness of the filter.\ 
For this set of parameters, the CC signal is large enough that the CC signal is also visible in the full signal, 
as illustrated in the right panel. 

\vs 

The oscillatory bands mainly run parallel to the folded edge.\ 
This is because the $v_1$ oscillation dominants the oscillatory components, which depends only on $x\!+\!y\hs$, 
\begin{equation}
 2\tnu\ln v_1=-2\tnu\ln\!\frac{\,1\!+\!x\!+\!y\,}{\,2\,}
 \!\simeq\!-\tnu(x\!+\!y\!-\!1)\,.
 \label{bandphase}
\end{equation}
To further illustrate this $v_1$ oscillation, the colored line in Fig.\,\ref{fig:osc-comp} 
shows a section of the filtered signal in Fig.\,\ref{filteredmaps}, 
whereas the black dashed and dash-dotted curves in Fig.\,\ref{fig:osc-comp} 
present the results with other inputs of model parameters for comparison.\ 
More generally, in other parameter regimes, $v_2$ and $v_3$ oscillations can also play roles. 

\vs 

It is important to note that in the previous analytical studies for CC signals 
with a large chemical potential, most attentions were paid to the squeezed limit only  
due to calculation challenge.\ 
However, as shown in the middle panel of Fig.\,\ref{filteredmaps}, we demonstrate 
that the squeezed limit in the corner of $x\!\rightarrow\! 1$ and $y\!\rightarrow\! 0$
is less visible, whereas the $v_1$ CC signal parallel to the folded limit is much stronger. 

\vs 

The stronger CC signal beyond the squeezed limit can be understood in a physical way
as follows.\ The CC signal arises from particle production.\ 
In the large $\tnu$ limit, the particles are produced when their wavelengths 
are much shorter than the Hubble radius, and the phase of the particle varies 
many cycles before the Hubble-crossing.\ This signal is recorded in the $v_i$ CC signals 
before the Hubble-crossing, which contains a wealth of information. 

\vs 

In contrast, the squeezed limit arises after this $k$-mode exits the Hubble horizon, where the particle number is already diluted due to the expansion of the universe.\ Thus, the squeezed limit is not as effective when searching CC signals with a large effective mass parameter $\tnu\hs$.

\vspace*{2.5mm}
\sect{6.\,Conclusions}

In this work, we derived for the first time an exact analytic formula for the full primordial bispectrum
generated by Majorana fermion triangle loops at finite chemical potential.\
By expanding about the folded configuration, we computed the fermion loop integral without 
assuming any special momentum triangle configuration.\ 
The derived series in Eq.\eqref{foldseries} includes all fermion helicities and SK time orderings
without relying on numerical integration.\
It converges for general momentum triangles and for arbitrary positive masses and chemical potentials.

\vs

At large chemical potential ($\tlambda\!\gg\!1$), we derived the leading smooth background
for a general momentum triangle.\
This background arises because all three inflaton modes respond to the same fluctuation in fermion occupation.\
For small fermion mass $\m$, we analytically separated the leading CC signals of order $\m^2\tlambda^3$ from the background of order $\m^2\tlambda^5$.\
We traced the CC signals to the interference of two amplitudes for producing the same fermion pair,
one involving a single inflaton mode $k_i$ and the other involving the remaining two inflaton modes.\
The three choices of $k_i$ give rise to oscillations in $\ln v_i$, where $v_i\!=\!2k_i/k_t$.

\vs

We then applied a filter directly to the numerically computed full bispectrum.\
By selecting oscillations at frequency $2\tnu$ in each $\ln v_i$, we isolated the CC signals
from the smooth background.\
For the considered parameter space, we found a much stronger CC signal in the $v_1$ channel
at the comparable-momenta configuration than in the squeezed limit\,\cite{Song}.\
These oscillations form bands parallel to the folded edge.\
Our study opens a new avenue for probing particles with oscillation frequency
by searching for CC signals along all three $v_i$ directions and in the full shape.\
The detailed technical aspects related to the main text of this Letter are presented 
in the Supplemental Material \,\cite{Sup}.

\vspace*{3mm}
\noindent  
{\bf Acknowledgments}
\\[0.8mm]
We used GPT-6 Astra to assist with and cross-check our analysis.\ 
We independently verified our methods and results for the closed-form correlation functions 
through machine-checked formal proofs in Lean.\ 
We take full responsibility for this work.\
This research was supported in part by the National Natural Science Foundation of China (NSFC)
under Grants No.\,12435005 and No.\,12175136,
by Shenzhen Science and Technology Program
(Grant No.\,JCYJ2024 0813150911015),
by the State Key Laboratory of Dark Matter Physics,
by the Key Laboratory for Particle Astrophysics and Cosmology (MOE),
and by the Shanghai Key Laboratory for Particle Physics and Cosmology.\
Y.W.\ was supported in part by the RGC Research Fellow Grant RFS2425-6S02 
from the Research Grants Council of Hong Kong.

\makeatletter
\AtBeginEnvironment{thebibliography}{%
  \let\CCbibinfo\bibinfo
  \def\bibinfo#1#2{%
    \ifstrequal{#1}{title}{\unskip\@ifnextchar,{\@gobble}{\space}}%
      {\ifstrequal{#1}{howpublished}{\mbox{#2}}{\CCbibinfo{#1}{#2}}}}%
}
\makeatother
\bibliography{references}

@article{Aoki:2026olh,
  author={Aoki, Shuntaro and Strumia, Alessandro},
  title={{Cosmological collider signals of modular spontaneous CP breaking}},
  journal={J. High Energy Phys.}, volume={2026}, number={09}, year={2026}, pages={109},
  doi={10.1007/JHEP09(2026)109}, archivePrefix={arXiv}, eprint={2604.05548v3}, primaryClass={hep-ph},
  note={For the calculation with complete soft modes see \href{https://arxiv.org/abs/2604.05548v4}{arXiv:2604.05548v4}}
}

@misc{You:2026CC,
  year          = {2026},
  author        = {You, J. and Song, L. and Han, C. and He, H.-J. and Chen, X. and Xianyu, Z.-Z.},
  title         = {{Cosmological Collider Signatures from Right-Handed Neutrino Loop}},
  eprint        = {2605.21419},
  archivePrefix = {arXiv},
  primaryClass  = {hep-ph},
  doi           = {10.48550/arXiv.2605.21419}
}

@misc{Song,
  author={Song, Linghao and You, Jingtao and Cheng, Ming and He, Hong-Jian and Chen, Xingang},
  title={Complete Cosmological Collider Signatures from Right-handed Neutrino Loops},
  year={2026}, archivePrefix={arXiv}, eprint={2611.23220}, primaryClass={hep-ph}
}

@misc{Liu,
  author={Liu, Haoyuan and Wang, Lian-Tao and Xianyu, Zhong-Zhi and Zang, Jiaju and Zhong, Yi-Ming},
  title={Cosmological Collider Search for Heavy Fermions with Chemical Potential},
  year={2026}, archivePrefix={arXiv}, eprint={2612.23544v1}, primaryClass={hep-ph}
}

@misc{AHM,
  author={Arkani-Hamed, Nima and Maldacena, Juan},
  title={Cosmological Collider Physics},
  year={2015}, archivePrefix={arXiv}, eprint={1503.08043}, primaryClass={hep-th}
}

@article{Chen,
  author={Chen, Xingang and Wang, Yi and Xianyu, Zhong-Zhi},
  title={Neutrino Signatures in Primordial Non-Gaussianities},
  journal={J. High Energy Phys.}, volume={2018}, number={09}, year={2018}, pages={022},
  doi={10.1007/JHEP09(2018)022}, archivePrefix={arXiv}, eprint={1805.02656}, primaryClass={hep-ph}
}

@article{Wang,
  author={Wang, Lian-Tao and Xianyu, Zhong-Zhi},
  title={In Search of Large Signals at the Cosmological Collider},
  journal={J. High Energy Phys.}, volume={2020}, number={02}, year={2020}, pages={044},
  doi={10.1007/JHEP02(2020)044}, archivePrefix={arXiv}, eprint={1910.12876}, primaryClass={hep-ph}
}

@article{Creminelli,
  author={Creminelli, Paolo and Nicolis, Alberto and Senatore, Leonardo and Tegmark, Max and Zaldarriaga, Matias},
  title={Limits on non-Gaussianities from WMAP data},
  journal={J. Cosmol. Astropart. Phys.},volume={2006}, number={05}, year={2006}, pages={004},
  doi={10.1088/1475-7516/2006/05/004},archivePrefix={arXiv},eprint={astro-ph/0509029}
}

@article{Planck,
  author={Akrami, Y. and others}, collaboration={Planck},
  title={Planck 2018 results. IX. Constraints on primordial non-Gaussianity},
  journal={Astron. Astrophys.}, volume={641}, year={2020}, pages={A9},
  doi={10.1051/0004-6361/201935891}, archivePrefix={arXiv}, eprint={1905.05697}, primaryClass={astro-ph.CO}
}

@misc{HI,
  author={Ansari, R. and others}, collaboration={Cosmic Visions 21 cm},
  title={Inflation and Early Dark Energy with a Stage II Hydrogen Intensity Mapping Experiment},
  year={2018},archivePrefix={arXiv},eprint={1810.09572}, primaryClass={astro-ph.CO}
}

@article{SolidAngle,
  author={van Oosterom, A. and Strackee, J.},
  title={The solid angle of a plane triangle},
  journal={IEEE Trans. Biomed. Eng.}, volume={BME-30}, year={1983},
  pages={125--126}, doi={10.1109/TBME.1983.325207}
}

@article{Singularity,
  author={Flajolet, Philippe and Odlyzko, Andrew},
  title={Singularity analysis of generating functions},
  journal={SIAM J. Discrete Math.}, volume={3}, year={1990},
  pages={216--240}, doi={10.1137/0403019}
}

@misc{McCune,
  author={McCune, Amara},
  title={Massive de Sitter correlators at one loop},
  year={2026}, archivePrefix={arXiv}, eprint={2611.31214}, primaryClass={hep-th}
}

@article{AdsheadSfakianakis,
  author={Adshead, Peter and Sfakianakis, Evangelos I.},
  title={Fermion production during and after axion inflation},
  journal={J. Cosmol. Astropart. Phys.}, volume={2015}, number={11}, year={2015}, pages={021},
  doi={10.1088/1475-7516/2015/11/021}, archivePrefix={arXiv}, eprint={1508.00891}, primaryClass={hep-ph}
}

@article{QSFI,
  author={Chen, X. and Wang, Y.},
  title={{Quasi-Single Field Inflation and Non-Gaussianities}},
  journal={J. Cosmol. Astropart. Phys.}, volume={2010}, number={04}, year={2010}, pages={027},
  doi={10.1088/1475-7516/2010/04/027}, archivePrefix={arXiv}, eprint={0911.3380}, primaryClass={hep-th}
}

@article{Chen:2015lza,
  author={Chen, Xingang and Namjoo, Mohammad Hossein and Wang, Yi},
  title={{Quantum Primordial Standard Clocks}},
  journal={J. Cosmol. Astropart. Phys.}, volume={2016}, number={02}, year={2016}, pages={013},
  doi={10.1088/1475-7516/2016/02/013}, archivePrefix={arXiv}, eprint={1509.03930}, primaryClass={astro-ph.CO}
}

@misc{Qin:2026yuo,
  author={Qin, Zhehan and Xianyu, Zhong-Zhi},
  title={{Cosmological Collider Signals From a Triangle Loop}},
  year={2026}, archivePrefix={arXiv}, eprint={2609.09288}, primaryClass={hep-th}
}

@article{AdsheadPhen,
  author={Adshead, P. and Pearce, L. and Peloso, M. and Roberts, M. A. and Sorbo, L.},
  title={{Phenomenology of fermion production during axion inflation}},
  journal={J. Cosmol. Astropart. Phys.}, volume={2018}, number={06}, year={2018}, pages={020},
  doi={10.1088/1475-7516/2018/06/020}, archivePrefix={arXiv}, eprint={1803.04501}, primaryClass={astro-ph.CO}
}

@article{Hook,
  author={Hook, A. and Huang, J. and Racco, D.},
  title={{Searches for other vacua. Part II. A new Higgstory at the cosmological collider}},
  journal={J. High Energy Phys.}, volume={2020}, number={01}, year={2020}, pages={105},
  doi={10.1007/JHEP01(2020)105}, archivePrefix={arXiv}, eprint={1907.10624}, primaryClass={hep-ph}
}

@article{Hook:2019vcn,
  author={Hook, Anson and Huang, Junwu and Racco, Davide},
  title={{Minimal signatures of the Standard Model in non-Gaussianities}},
  journal={Phys. Rev. D}, volume={101}, number={2}, year={2020}, pages={023519},
  doi={10.1103/PhysRevD.101.023519}, archivePrefix={arXiv}, eprint={1908.00019}, primaryClass={hep-ph}
}

@article{Sou:2021juh,
  author={Sou, Chon Man and Tong, Xi and Wang, Yi},
  title={{Chemical-potential-assisted particle production in FRW spacetimes}},
  journal={J. High Energy Phys.}, volume={2021}, number={06}, year={2021}, pages={129},
  doi={10.1007/JHEP06(2021)129}, archivePrefix={arXiv}, eprint={2104.08772}, primaryClass={hep-th}
}

@misc{Han:2026FermionBubble,
  author={Han, Chengcheng and Lei, Zhanhong and Qin, Zhehan and Yin, Wuzhou},
  title={{Cosmological Collider Signals from Fermion Bubble Loops with a Chemical Potential}},
  year={2026}, archivePrefix={arXiv}, eprint={2611.20919}, primaryClass={hep-ph}
}

@article{Xianyu:2022jwk,
  author={Xianyu, Zhong-Zhi and Zhang, Hongyu},
  title={{Bootstrapping one-loop inflation correlators with the spectral decomposition}},
  journal={J. High Energy Phys.}, volume={2023}, number={04}, year={2023}, pages={103},
  doi={10.1007/JHEP04(2023)103}, archivePrefix={arXiv}, eprint={2211.03810}, primaryClass={hep-th}
}

@misc{Deng:2026RHN,
  author={Deng, Weiyi and Han, Chengcheng and Yin, Wuzhou and Ju, Tong},
  title={{Right-Handed Neutrino Production by an Axion-like Inflaton: Implications for Leptogenesis}},
  year={2026}, archivePrefix={arXiv}, eprint={2607.13592}, primaryClass={hep-ph}
}

@article{Babich:2004Shape,
  author={Babich, Daniel and Creminelli, Paolo and Zaldarriaga, Matias},
  title={{The shape of non-Gaussianities}},
  journal={J. Cosmol. Astropart. Phys.}, volume={2004}, number={08}, year={2004}, pages={009},
  doi={10.1088/1475-7516/2004/08/009}, archivePrefix={arXiv}, eprint={astro-ph/0405356}
}

@misc{Kumar:2026dih,
  author={Kumar, Soubhik and Lu, Qianshu and Xianyu, Zhong-Zhi and Zhang, Yisong},
  title={{Scalars at the Cosmological Collider: Full Shapes of Tree Diagrams and Bispectrum Searches using Planck Data}},
  year={2026}, archivePrefix={arXiv}, eprint={2604.07434}, primaryClass={hep-ph}
}

@article{Tong:2021wai,
  author={Tong, Xi and Wang, Yi and Zhu, Yuhang},
  title={{Cutting rule for cosmological collider signals: a bulk evolution perspective}},
  journal={J. High Energy Phys.}, volume={2022}, number={03}, year={2022}, pages={181},
  doi={10.1007/JHEP03(2022)181}, archivePrefix={arXiv}, eprint={2112.03448}, primaryClass={hep-th}
}

@article{Qin:2023bjk,
  author={Qin, Zhehan and Xianyu, Zhong-Zhi},
  title={{Inflation correlators at the one-loop order: nonanalyticity, factorization, cutting rule, and OPE}},
  journal={J. High Energy Phys.}, volume={2023}, number={09}, year={2023}, pages={116},
  doi={10.1007/JHEP09(2023)116}, archivePrefix={arXiv}, eprint={2304.13295}, primaryClass={hep-th}
}

@article{Qin:2024gtr,
    author = "Qin, Zhehan",
    title = "{Cosmological correlators at the loop level}",
    eprint = "2411.13636",
    archivePrefix = "arXiv",
    primaryClass = "hep-th",
    doi = "10.1007/JHEP03(2025)051",
    journal = {J. High Energy Phys.},
    volume = "2025",
    number = "03",
    pages = "051",
    year = "2025"
}

@article{Han:2024qbw,
    author = "Han, Chengcheng and He, Hong-Jian and Song, Linghao and You, Jingtao",
    title = "{Cosmological signatures of neutrino seesaw mechanism}",
    eprint = "2412.21045",
    archivePrefix = "arXiv",
    primaryClass = "",
    doi = "10.1103/b7hv-3h2p",
    journal = "Phys. Rev. D",
    volume = "112",
    number = "8",
    pages = "L081309",
    year = "2025"
}

@article{You:2024hit,
    author = "You, Jingtao and Song, Linghao and He, Hong-Jian and Han, Chengcheng",
    title = "{Cosmological non-Gaussianity from the neutrino seesaw mechanism}",
    eprint = "2412.16033",
    archivePrefix = "arXiv",
    primaryClass = "",
    doi = "10.1103/lhmk-ycfr",
    journal = "Phys. Rev. D",
    volume = "112",
    number = "8",
    pages = "083555",
    year = "2025"
}

@article{Ema,
  author        = {Ema, Y. and Mukaida, K.},
  title         = {{Cutting rule for in-in correlators and cosmological collider}},
  journal       = {J. High Energy Phys.},
  volume        = {2024},
  number        = {12},
  year          = {2024},
  pages         = {194},
  eprint        = {2409.07521},
  doi           = {10.1007/JHEP12(2024)194},
  primaryClass  = {hep-th},
  archivePrefix = {arXiv}
}

@article{Chen:2009we,
    archiveprefix = {arXiv},
    author = {Chen, Xingang and Wang, Yi},
    doi = {10.1103/PhysRevD.81.063511},
    eprint = {0909.0496},
    journal = {Phys. Rev. D},
    pages = {063511},
    primaryclass = {astro-ph.CO},
    title = {{Large non-Gaussianities with Intermediate Shapes from Quasi-Single Field Inflation}},
    volume = {81},
    year = {2010}}

@article{Noumi:2012vr,
    archiveprefix = {arXiv},
    author = {Noumi, Toshifumi and Yamaguchi, Masahide and Yokoyama, Daisuke},
    doi = {10.1007/JHEP06(2013)051},
    eprint = {1211.1624},
    journal = {J. High Energy Phys.},
    pages = {051},
    primaryclass = {hep-th},
    title = {{Effective field theory approach to quasi-single field inflation and effects of heavy fields}},
    volume = {2013},
    number = {06},
    year = {2013}}

@article{Chen:2010xka,
    archiveprefix = {arXiv},
    author = {Chen, Xingang},
    doi = {10.1155/2010/638979},
    eprint = {1002.1416},
    journal = {Adv. Astron.},
    pages = {638979},
    primaryclass = {astro-ph.CO},
    title = {{Primordial Non-Gaussianities from Inflation Models}},
    volume = {2010},
    year = {2010}}

@article{Wang:2013zva,
    archiveprefix = {arXiv},
    author = {Wang, Yi},
    doi = {10.1088/0253-6102/62/1/19},
    eprint = {1303.1523},
    journal = {Commun. Theor. Phys.},
    pages = {109--166},
    primaryclass = {hep-th},
    title = {{Inflation, Cosmic Perturbations and Non-Gaussianities}},
    volume = {62},
    year = {2014}}

@article{Xianyu220501692,
    archiveprefix = {arXiv},
    author = {Qin, Zhehan and Xianyu, Zhong-Zhi},
    doi = {10.1007/JHEP10(2022)192},
    eprint = {2205.01692},
    journal = {J. High Energy Phys.},
    pages = {192},
    primaryclass = {hep-th},
    title = {{Phase information in cosmological collider signals}},
    volume = {2022},
    number = {10},
    year = {2022}}

@article{Qin:2022fbv,
    archiveprefix = {arXiv},
    author = {Qin, Zhehan and Xianyu, Zhong-Zhi},
    doi = {10.1007/JHEP04(2023)059},
    eprint = {2208.13790},
    journal = {J. High Energy Phys.},
    pages = {059},
    primaryclass = {hep-th},
    title = {{Helical inflation correlators: partial Mellin-Barnes and bootstrap equations}},
    volume = {2023},
    number = {04},
    year = {2023}}

@article{Meerburg:2019qqi,
    author = "Meerburg, P. Daniel and others",
    title = "{Primordial Non-Gaussianity}",
    eprint = "1903.04409",
    archivePrefix = "arXiv",
    primaryClass = "astro-ph.CO",
    reportNumber = "FERMILAB-PUB-19-140-A",
    journal = "Bull. Am. Astron. Soc.",
    volume = "51",
    number = "3",
    pages = "107",
    year = "2019"
}

@misc{Achucarro:2022qrl,
    author = "Ach{\'u}carro, Ana and others",
    title = "{Inflation: Theory and Observations}",
    eprint = "2203.08128",
    archivePrefix = "arXiv",
    primaryClass = "astro-ph.CO",
    month = "3",
    year = "2022"
}

@article{Baumann160703735,
    author = "Lee, Hayden and Baumann, Daniel and Pimentel, Guilherme L.",
    title = "{Non-Gaussianity as a Particle Detector}",
    eprint = "1607.03735",
    archivePrefix = "arXiv",
    primaryClass = "hep-th",
    doi = "10.1007/JHEP12(2016)040",
    journal = {J. High Energy Phys.},
    volume = "2016",
    number = "12",
    pages = "040",
    year = "2016"
}

@article{Chen:2016uwp,
    author = "Chen, Xingang and Wang, Yi and Xianyu, Zhong-Zhi",
    title = "{Standard Model Background of the Cosmological Collider}",
    eprint = "1610.06597",
    archivePrefix = "arXiv",
    primaryClass = "hep-th",
    doi = "10.1103/PhysRevLett.118.261302",
    journal = "Phys. Rev. Lett.",
    volume = "118",
    number = "26",
    pages = "261302",
    year = "2017"
}

@article{Chen:2016hrz,
    author = "Chen, Xingang and Wang, Yi and Xianyu, Zhong-Zhi",
    title = "{Standard Model Mass Spectrum in Inflationary Universe}",
    eprint = "1612.08122",
    archivePrefix = "arXiv",
    primaryClass = "hep-th",
    doi = "10.1007/JHEP04(2017)058",
    journal = {J. High Energy Phys.},
    volume = "2017",
    number = "04",
    pages = "058",
    year = "2017"
}

@article{Lu:2019tjj,
    author = "Lu, Shiyun and Wang, Yi and Xianyu, Zhong-Zhi",
    title = "{A Cosmological Higgs Collider}",
    eprint = "1907.07390",
    archivePrefix = "arXiv",
    primaryClass = "hep-th",
    doi = "10.1007/JHEP02(2020)011",
    journal = {J. High Energy Phys.},
    volume = "2020",
    number = "02",
    pages = "011",
    year = "2020"
}

@article{Cui:2021iie,
    author = "Cui, Yanou and Xianyu, Zhong-Zhi",
    title = "{Probing Leptogenesis with the Cosmological Collider}",
    eprint = "2112.10793",
    archivePrefix = "arXiv",
    primaryClass = "hep-ph",
    doi = "10.1103/PhysRevLett.129.111301",
    journal = "Phys. Rev. Lett.",
    volume = "129",
    number = "11",
    pages = "111301",
    year = "2022"
}

@article{Sleight:2019mgd,
    author = "Sleight, Charlotte",
    title = "{A Mellin Space Approach to Cosmological Correlators}",
    eprint = "1906.12302",
    archivePrefix = "arXiv",
    primaryClass = "hep-th",
    doi = "10.1007/JHEP01(2020)090",
    journal = {J. High Energy Phys.},
    volume = "2020",
    number = "01",
    pages = "090",
    year = "2020"
}

@article{Werth:2024mjg,
    author = "Werth, Denis",
    title = "{Spectral representation of cosmological correlators}",
    eprint = "2409.02072",
    archivePrefix = "arXiv",
    primaryClass = "hep-th",
    doi = "10.1007/JHEP12(2024)017",
    journal = {J. High Energy Phys.},
    volume = "2024",
    number = "12",
    pages = "017",
    year = "2024"
}

@misc{Liu:2026jzn,
    author = "Liu, Haoyuan and Qin, Zhehan and Wu, Jiayi and Xianyu, Zhong-Zhi and Zhang, Hongyu",
    title = "{On-Shell Bootstrap of Loop Inflation Correlators with Spectral Dispersion}",
    eprint = "2606.02686",
    archivePrefix = "arXiv",
    primaryClass = "hep-th",
    month = "6",
    year = "2026"
}

@article{Goodhew:2020hob,
    author = "Goodhew, Harry and Jazayeri, Sadra and Pajer, Enrico",
    title = "{The Cosmological Optical Theorem}",
    eprint = "2009.02898",
    archivePrefix = "arXiv",
    primaryClass = "hep-th",
    doi = "10.1088/1475-7516/2021/04/021",
    journal = {J. Cosmol. Astropart. Phys.},
    volume = "2021",
    number = "04",
    pages = "021",
    year = "2021"
}

@article{Melville:2021lst,
    author = "Melville, Scott and Pajer, Enrico",
    title = "{Cosmological Cutting Rules}",
    eprint = "2103.09832",
    archivePrefix = "arXiv",
    primaryClass = "hep-th",
    doi = "10.1007/JHEP05(2021)249",
    journal = {J. High Energy Phys.},
    volume = "2021",
    number = "05",
    pages = "249",
    year = "2021"
}

@article{Qin:2023nhv,
    author = "Qin, Zhehan and Xianyu, Zhong-Zhi",
    title = "{Nonanalyticity and on-shell factorization of inflation correlators at all loop orders}",
    eprint = "2308.14802",
    archivePrefix = "arXiv",
    primaryClass = "hep-th",
    doi = "10.1007/JHEP01(2024)168",
    journal = {J. High Energy Phys.},
    volume = "2024",
    number = "01",
    pages = "168",
    year = "2024"
}

@article{Aoki:2026vbc,
    author = "Aoki, Shuntaro and Qin, Zhehan and Yamaguchi, Masahide and Zhu, Yuhang",
    title = "{Fermionic bubble loop in cosmological collider revisited: exact signals from spectral and Mellin-Barnes methods}",
    eprint = "2605.28054",
    archivePrefix = "arXiv",
    primaryClass = "hep-th",
    reportNumber = "RIKEN-iTHEMS-Report-26",
    doi = "10.1007/JHEP11(2026)023",
    journal = {J. High Energy Phys.},
    volume = "2026",
    number = "11",
    pages = "023",
    year = "2026"
}

@misc{McCune:2026vqb,
    author = "McCune, Amara",
    title = "{Massive de Sitter Correlators as Finite Mellin-Barnes Integrals}",
    eprint = "2610.10921",
    archivePrefix = "arXiv",
    primaryClass = "hep-th",
    month = "10",
    year = "2026"
}

@article{Chen:2016LoopSM,
  author={Chen, Xingang and Wang, Yi and Xianyu, Zhong-Zhi},
  title={{Loop Corrections to Standard Model Fields in Inflation}},
  journal={J. High Energy Phys.}, volume={2016}, number={08}, year={2016}, pages={051},
  doi={10.1007/JHEP08(2016)051}, archivePrefix={arXiv}, eprint={1604.07841}, primaryClass={hep-th}
}

@footnote{Sup,
  note = {Supplemental Material.}
}

\end{document}